\documentclass[prd,twocolumn,superscriptaddress,nofootinbib,floatfix]{revtex4-2}

\usepackage{amsmath,amssymb}
\usepackage{graphicx}
\usepackage{booktabs}
\usepackage{xcolor}
\usepackage[colorlinks=true,linkcolor=blue!60!black,citecolor=blue!60!black,urlcolor=blue!60!black]{hyperref}
\usepackage{orcidlink}
\graphicspath{{figures/}}
\newcommand{\gD}{g_{\mathrm D}}
\newcommand{\sqs}{\sqrt{s}}
\newcommand{\abinv}{\mathrm{ab}^{-1}}
\newcommand{\MMbar}{M\bar M}
\newcommand{\kt}{\tilde\kappa}
\newcommand{\Lfive}{L_{5\sigma}}
\newcommand{\Nfive}{N_{5\sigma}}

\newlength{\fullfig}   

\AtBeginDocument{\setlength{\fullfig}{\textwidth}}
\newcommand{\colfig}{\linewidth}

\newcommand{\PaperAbstract}{%
We study the discovery and the spin determination of Dirac magnetic monopoles of spin 0,
$\frac12$ and 1 at a muon collider with $\sqrt{s} = 3$, 7.6 and 10~TeV.
The monopole pairs are produced in Drell--Yan annihilation and in photon fusion, with
velocity-dependent and velocity-independent couplings.
We generate the events with validated effective models and simulate a Geant4 model of the
MAIA detector with Ahlen's energy loss.
Near threshold the monopoles are slow and reach the tracker nanoseconds late: with the
standard timing window the selection efficiency vanishes 10--20\% below the kinematic limit,
while a 25~ns readout window keeps it above 90\%.
With this delayed readout a $5\sigma$ observation reaches 1.49, 3.78 and 4.95~TeV at the
three energies.
Our simulation of the beam-induced background shows that it swamps this selection.
In our estimate, which still has to be confirmed with the full background simulation,
deposits of at least 3000 times the minimum ionization on at least ten tracker layers
remove it, and the reach stays at or above 1.47, 3.70 and 4.80~TeV.
To determine the spin we use the Neyman--Pearson likelihood ratio built from the exact
matrix elements.
A neural network trained on tracker observables needs a median of 6\% more events than this
optimal test.
A Drell--Yan scalar and fermion, the case that respects tree-level unitarity, are separated
at $5\sigma$ with 40--100 events; the detector, the network and the shape uncertainties
together change the required luminosity by at most 12\%, and the spin is determined close
to the kinematic limit within the baseline luminosity.
Photon fusion and spin-1 Drell--Yan production violate tree-level unitarity, and we treat
them as benchmark models.}

\begin{document}

\title{Discovery Reach and Spin Identification of Magnetic Monopoles at a Muon Collider }
\author{M. Tayyab Javaid\,\orcidlink{0009-0000-8145-9574}}
\affiliation{Federal Urdu University of Arts, Science and Technology, Islamabad, Pakistan}

\author{Haroon Sagheer\,\orcidlink{0000-0002-9458-4195}}
\affiliation{Riphah International University, Islamabad, Pakistan}

\author{Ijaz Ahmed}
\email{ijaz.ahmed@fuuast.edu.pk}
\affiliation{Federal Urdu University of Arts, Science and Technology, Islamabad, Pakistan}

\author{Danial Farooq}
\affiliation{Federal Urdu University of Arts, Science and Technology, Islamabad, Pakistan}

\author{Jamil Muhammad}
\affiliation{Department of Physics, Konkuk University, Seoul 05029, South Korea}

\begin{abstract}
\PaperAbstract
\end{abstract}

\maketitle

\section{Introduction}
\label{sec:intro}

Dirac showed that a single magnetic monopole anywhere in the universe makes the electric
charge quantized, provided the product of electric and magnetic charges obeys
$e g = 2\pi n$ in natural Heaviside--Lorentz units~\cite{Dirac:1931kp,Dirac:1948um}.
The smallest magnetic charge is then $\gD = 2\pi/e = e/(2\alpha) \simeq 68.5\,e$.
Monopoles also appear as classical solutions in every grand-unified theory with a
compact gauge group broken to a subgroup containing U(1)~\cite{tHooft:1974kcl,Polyakov:1974ek}.
Reviews of the theory and of the searches are given in
Refs.~\cite{Milton:2006cp,Mavromatos:2020gwk}.

At colliders the search has been led by MoEDAL, which uses passive nuclear-track detectors
and trapping volumes~\cite{MoEDAL:2014ttp,MoEDAL:2016lxh,MoEDAL:2017vhz,MoEDAL:2019ort,MoEDAL:2023ost},
and by ATLAS, which looks for highly ionizing tracks in the transition-radiation tracker
and narrow energy deposits in the electromagnetic
calorimeter~\cite{ATLAS:2019wkg,ATLAS:2023esy}.
Monopole production through the Schwinger mechanism in strong magnetic fields has been
probed in heavy-ion collisions~\cite{MoEDAL:2021vix,ATLAS:2024nzp,Gould:2019myj}.
None of these searches has found a monopole, and the mass limits for Dirac monopoles
produced through Drell--Yan (DY) or photon fusion (PF) are now in the TeV range.

The large magnetic charge makes the coupling to the photon non-perturbative:
$\alpha_g = \gD^2/(4\pi) = 1/(4\alpha) \simeq 34$.
Fixed-order cross sections are therefore not predictions in the usual sense.
Most collider studies adopt effective Lagrangians, in which the monopole is treated as
a point particle of spin 0, $\tfrac12$ or 1 with a magnetic coupling $\gD$ to the photon.
Two variants are in common use: a $\beta$-independent coupling $g = \gD$, and a
velocity-dependent coupling $g(\beta) = \gD\,\beta$, which becomes perturbative close
to threshold~\cite{Baines:2018ltl,Baines:2019ebg,Song:2021vpo}.
For composite ('t~Hooft--Polyakov) monopoles, pair production in elementary collisions
may be strongly suppressed~\cite{Drukier:1981fq}.
The results below should therefore be read as benchmarks for point-like monopoles
described by these effective Lagrangians, as in all the experimental searches cited above.

A multi-TeV muon collider would combine the energy reach of a hadron machine with the
clean initial state of a lepton
collider~\cite{Delahaye:2019omf,AlAli:2021let,Accettura:2023ked}, and it is one of the
options discussed for the 2026 update of the European Strategy for Particle
Physics~\cite{deBlas:2025gyz}.
The International Muon Collider Collaboration (IMCC) has set out a staged programme
with $\sqs = 3$~TeV and an integrated luminosity of $1\,\abinv$, followed by
$\sqs = 10$~TeV with
$10\,\abinv$~\cite{InternationalMuonCollider:2024jyv,Palmer:2026nal}.
A recent comparison of future colliders also considered an implementation at CERN
with $\sqs = 7.6$~TeV and $10\,\abinv$~\cite{Arduini:2025hor}.
Two detector concepts have been worked out for the 10~TeV
machine~\cite{MAIA:2025hzm,Andreetto:2025mrd}.
Both must cope with a large beam-induced background (BIB) from muon decays along the
ring~\cite{Bartosik:2020xwr,Collamati:2021sbv}.
To reduce the BIB, the interaction region is shielded by tungsten nozzles, and the
tracker hits are read out in narrow time windows around the arrival time of a particle
moving at the speed of light.

At a muon collider a monopole pair can be produced in $\mu^+\mu^-$ annihilation through an
$s$-channel photon (DY), or in the fusion of two photons radiated by the
beams (PF).
The only earlier dedicated study, by Yang \textit{et al.}~\cite{Yang:2022ilt}, considered
$\sqs = 30$~TeV, computed the annihilation cross sections analytically together with
partial-wave unitarity bounds, and compared annihilation with vector-boson fusion using
MadGraph.
It did not simulate a detector, and it did not include radiation from the initial muons.

In this paper we study Dirac monopoles of spin 0, $\tfrac12$ and 1 at the three
energies above, through both mechanisms and both coupling schemes.
We generate events with MadGraph5\_aMC@NLO~\cite{Alwall:2014hca,Frixione:2021zdp},
including initial-state radiation for DY and the muon photon flux for PF,
and we validate the hard processes and the photon flux against independent calculations.
We then propagate the monopoles through a full Geant4~\cite{GEANT4:2002zbu,Allison:2006ve,Allison:2016lfl}
model of the MAIA detector~\cite{MAIA:2025hzm}, with the monopole energy loss of
Ahlen~\cite{Ahlen:1978jy,Ahlen:1980xr,Ahlen:1982mx} and the MAIA magnetic field.
Three questions are addressed.
\begin{enumerate}
\item How many monopoles leave a usable highly ionizing track, and where do they stop?
  Near threshold monopoles are slow, and their tracker hits arrive nanoseconds late.
  We quantify how many of them a standard timing window loses, and how much a delayed
  readout recovers.
\item How well can the spin of a discovered monopole be determined?
  We use the exact matrix elements to build the Neyman--Pearson likelihood
  ratio~\cite{Neyman:1933wgr}.
  It gives the best possible separation of the spin hypotheses, first at parton level,
  then after the detector selection, and with the main shape uncertainties.
\item How far in mass do discovery and spin determination reach once the detector, a
  realistic analysis, the systematic uncertainties and the BIB are included?
  We train gradient-boosted trees and a neural network on quantities measured by the
  tracker, compare them with the Neyman--Pearson bound on the same events, and vary the
  energy loss and the tracker response.
  We also simulate the components of the BIB to estimate how often it fakes a candidate.
\end{enumerate}

The paper is organized as follows.
Section~\ref{sec:model} defines the effective Lagrangians and our conventions.
Section~\ref{sec:generation} describes the event generation and its validation.
Section~\ref{sec:parton} gives the parton-level cross sections and the optimal spin test.
Sections~\ref{sec:detector} and~\ref{sec:efficiency} describe the detector simulation
and the selection efficiencies.
Section~\ref{sec:reach} gives the systematic uncertainties of the selection and the
discovery reach.
Section~\ref{sec:spindet} repeats the spin test at detector level, with the optimal test
and with machine-learning classifiers, and gives the spin-determination reach.
Section~\ref{sec:bib} estimates the fake candidates from the BIB with a simulation of its
components, and gives both reaches with a tighter selection that suppresses them in our
estimate.
We conclude in Sec.~\ref{sec:conclusions}.

\section{Effective description of monopole pair production}
\label{sec:model}

\subsection{Units and magnetic charge}

We use natural Heaviside--Lorentz units ($\hbar = c = 1$, $\alpha = e^2/4\pi$) throughout.
A monopole of magnetic charge $g$ at the origin produces the field
\begin{equation}
  \mathbf B(\mathbf r) = \frac{g}{4\pi}\,\frac{\hat{\mathbf r}}{r^2}.
  \label{eq:Bfield}
\end{equation}
The Dirac quantization condition reads $e g = 2\pi n$ with integer $n$, so that
\begin{equation}
  \gD = \frac{2\pi}{e} = \frac{e}{2\alpha} \simeq 68.5\,e,
  \qquad
  \alpha_g \equiv \frac{\gD^2}{4\pi} = \frac{1}{4\alpha} \simeq 34.3 .
  \label{eq:gD}
\end{equation}
We consider $n = 1$ only.

\subsection{Lagrangians}

We follow the effective field theory of Baines \textit{et al.}~\cite{Baines:2018ltl,Baines:2019ebg}.
The monopole is a point particle of mass $M$ and spin $S = 0$, $\tfrac12$ or 1.
It couples to the photon field $A_\mu$ like an electric charge,
with $e$ replaced by a magnetic coupling $g(\beta)$:
\begin{align}
  \mathcal L_0 &= (D_\mu\phi)^\dagger (D^\mu\phi) - M^2 \phi^\dagger\phi ,
  \label{eq:L0}\\
  \mathcal L_{1/2} &= \bar\psi\,(i\gamma^\mu D_\mu - M)\,\psi
     + \mathcal L_{\rm Pauli}(\kt) ,
  \label{eq:L12}\\
  \mathcal L_{1} &= -\tfrac12\, W^\dagger_{\mu\nu} W^{\mu\nu} + M^2 W^\dagger_\mu W^\mu
     + i\, g(\beta)\,\kappa\, W^\dagger_\mu W_\nu F^{\mu\nu} ,
  \label{eq:L1}
\end{align}
with $D_\mu = \partial_\mu + i g(\beta) A_\mu$ and $W_{\mu\nu} = D_\mu W_\nu - D_\nu W_\mu$.
The spin-$\tfrac12$ Pauli term,
$\mathcal L_{\rm Pauli} = -\big(g(\beta)\,\kt/2M\big)\,\bar\psi\sigma^{\mu\nu}\psi F_{\mu\nu}$,
adds an anomalous magnetic moment.
It gives the gyromagnetic ratio $g_R = 2(1 + 2\kt)$, the definition of Eq.~(24) of
Ref.~\cite{Baines:2018ltl}; for spin 1 the $\kappa$ term gives $g_R = 1 + \kappa$.
Appendix~\ref{app:moment} derives both and checks their signs.

Our benchmarks are $\kt = 0$ for spin $\tfrac12$ and $\kappa = 1$ for spin 1, both with
$g_R = 2$.
For spin $\tfrac12$, $\kt = 0$ is the only value for which the DY amplitude does not grow
with $\hat s$.
For spin 1, $\kappa = 1$ is the Yang--Mills value: the PF cross section then tends to a
constant at high energy, while for any other $\kappa$ it grows with $\hat s/M^2$.
No value of $\kappa$ removes the growth of the spin-1 DY amplitude
(Sec.~\ref{sec:unitarity}).

This treatment is phenomenological.
A monopole carries magnetic, not electric, charge, and a local Lagrangian that couples it
to the same photon as electric charges does not exist without extra structure.
The approach used here keeps the tree-level structure of the electric case and is the
one used to interpret the LHC
searches~\cite{MoEDAL:2019ort,MoEDAL:2023ost,ATLAS:2019wkg,ATLAS:2023esy}.

\subsection{Velocity-dependent coupling}

Because $\alpha_g \simeq 34$, a fixed-order calculation with $g = \gD$ is not
perturbative.
A common prescription~\cite{Baines:2018ltl,Song:2021vpo} replaces $\gD$ by
\begin{equation}
  g(\beta) = \gD\,\beta, \qquad
  \beta = \sqrt{1 - \frac{4M^2}{\hat s}} ,
  \label{eq:gbeta}
\end{equation}
where $\hat s$ is the squared invariant mass of the monopole pair and $\beta$ is the
velocity of either monopole in the pair rest frame.
The motivation is that a slow monopole interacts with matter like an electric charge
$\gD\beta$, as in the stopping-power formula~\cite{Ahlen:1978jy}.
Near threshold the effective coupling $\alpha_g\beta^2$ becomes small.
We show results for both $g = \gD\beta$ (``$\beta$-dependent'') and $g = \gD$
(``$\beta$-independent'').

The amplitude for $\mu^+\mu^- \to \gamma^* \to \MMbar$ contains one monopole vertex, and
the amplitude for $\gamma\gamma \to \MMbar$ contains two (or one seagull vertex
proportional to $g^2$).
Since $\beta$ is fixed by the event kinematics, the $\beta$-dependent cross section
follows exactly from the $\beta$-independent one by an event weight:
\begin{equation}
  w_\beta = \beta^{2k}, \qquad k = 1~(\text{DY}),\quad k = 2~(\text{PF}).
  \label{eq:betaweight}
\end{equation}
We generate all samples with $g = \gD$ and apply Eq.~\eqref{eq:betaweight} in the analysis.

\subsection{Drell--Yan cross sections}

For $\mu^+\mu^- \to \gamma^* \to \MMbar$ at fixed $\hat s$, with $g = \gD$, the
spin-0 and spin-$\tfrac12$ ($\kt = 0$) cross sections are
\begin{equation}
  \sigma_0 = \frac{\pi\alpha\alpha_g}{3\hat s}\,\beta^3 ,
  \qquad
  \sigma_{1/2} = \frac{2\pi\alpha\alpha_g}{3\hat s}\,\beta\,(3 - \beta^2) .
  \label{eq:dy}
\end{equation}
These are the QED results for $\mu^+\mu^- \to f\bar f$ and for a pair of charged scalars,
with $\alpha^2 \to \alpha\alpha_g$.
The general expressions for $\kt \neq 0$ and for spin 1 are given in
Ref.~\cite{Baines:2018ltl} for $q\bar q$ annihilation.
They carry the charge factor $\sum_q Q_q^2 = 5/9$, which must be replaced by 1 for a muon
beam.
Our formulas agree with those of Yang \textit{et al.}~\cite{Yang:2022ilt} for every spin,
once their magnetic-moment parameter is identified with $-\kt$.

While validating the setup we found two discrepancies in Ref.~\cite{Baines:2018ltl}.
First, the spin-0 PF cross section, Eq.~(18) there, is a factor 2 above the scalar-QED
result.
Its own Table~1, its UFO model and our calculation agree on the smaller value, so this is
a misprint that does not affect its numbers.
Second, the spin-$\tfrac12$ PF cross section for $\kt \neq 0$, Eqs.~(26) and~(28) there,
is not reproduced either by MadGraph with the published model or by our own trace
calculation from the Lagrangian.
The two agree with each other to 0.3\%.
Neither point affects our benchmarks, $\kt = 0$ and $\kappa = 1$.

\subsection{Partial-wave unitarity}
\label{sec:unitarity}

A tree-level cross section is meaningful only where the amplitude respects unitarity.
We expand the helicity amplitudes $\mathcal M_{fi}(\theta)$ of each process in partial
waves~\cite{Jacob:1959at},
\begin{equation}
  a_J^{fi} = \frac{N_{\rm id}\sqrt{\beta_i\beta_f}}{32\pi}
  \int_{-1}^{1} d\cos\theta\; d^J_{\lambda_i\lambda_f}(\theta)\,\mathcal M_{fi}(\theta),
  \label{eq:aJ}
\end{equation}
where $\lambda_i$ ($\lambda_f$) is the helicity difference of the initial (final) pair,
$\beta_{i,f} = 2|\vec p_{i,f}|/\sqrt{\hat s}$, and $N_{\rm id} = 1/\sqrt2$ for the identical
photons of PF and 1 otherwise.
With this normalization the cross section of one helicity channel is
$(16\pi/\hat s)\sum_J (2J+1)|a_J^{fi}|^2/\beta_i^2$ (with the factor $N_{\rm id}^2$ removed),
and $|S_{fi}| \le 1$ requires, for every $J$, that the largest singular value of the
matrix $a_J^{fi}$ over all helicity states does not exceed $\tfrac12$.
Our measure is therefore
\begin{equation}
  U = \max_J\, s_{\max}\!\left(a_J\right), \qquad U < \tfrac12 .
  \label{eq:U}
\end{equation}

We compute the complex helicity amplitudes with the MadGraph standalone code of the same
UFO models that generate our events, and project them numerically with Gauss--Legendre
quadrature (1024 nodes, $J \le 400$).
The projection passes four checks.
The helicity sum reproduces $|\mathcal M|^2$ to $10^{-15}$.
The DY amplitudes are pure $J = 1$ to $10^{-14}$, as they must be for $s$-channel photon
exchange.
The partial-wave sum reproduces the analytic cross sections to $10^{-8}$.
Finally, $U$ at $M = 0.3$ and $4$~TeV agrees to $10^{-15}$.
The muon mass is negligible, so $U$ depends only on $\beta$ (and on $\kappa$ or $\kt$).
The $\beta$-dependent coupling multiplies $U$ by $\beta^n$ [Eq.~\eqref{eq:betaweight}].

\begin{figure}[tbp]
  \centering
  \includegraphics[width=\colfig]{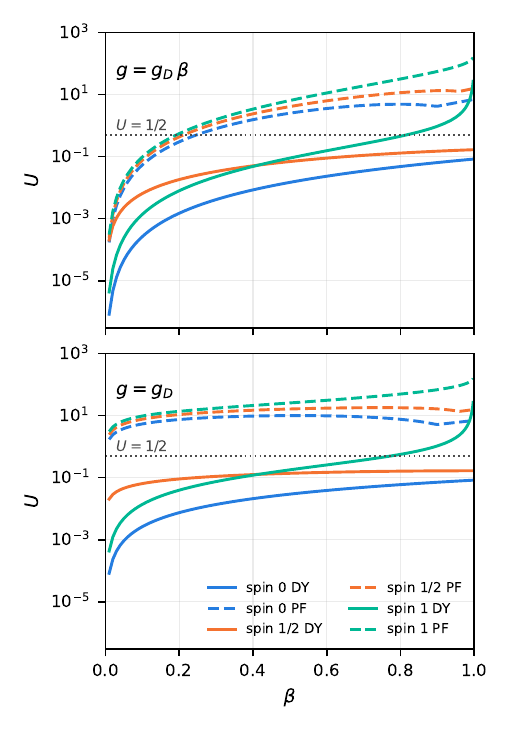}
  \caption{Largest partial-wave singular value $U$ [Eq.~\eqref{eq:U}] as a function of the
  monopole velocity $\beta$, for $\beta$-dependent (top) and $\beta$-independent (bottom)
  coupling. Solid: DY; dashed: PF. Benchmarks $\kt = 0$ (spin $\tfrac12$) and $\kappa = 1$
  (spin 1). Tree-level unitarity requires $U < \tfrac12$ (dotted).}
  \label{fig:unitarity}
\end{figure}

Figure~\ref{fig:unitarity} shows $U(\beta)$ for the six benchmark channels.
\begin{itemize}
\item \emph{DY, spin 0 and spin $\tfrac12$.} $U \le 0.083$ and $0.17$ at all $\beta$, for both
  couplings. These channels respect the bound everywhere, and they are the main results of
  this paper.
\item \emph{DY, spin 1.} $U$ crosses $\tfrac12$ at $\beta_U = 0.82$ ($g = \gD\beta$) and $0.77$
  ($g = \gD$). At $\hat s = s$ the bound is violated for $M < 0.87$, $2.2$, and $2.9$~TeV
  at $\sqrt s = 3$, $7.6$, and $10$~TeV for $g = \gD\beta$. A scan in $\kappa$ shows the
  growth for every value; it is mildest near $\kappa = 0$.
\item \emph{PF, all spins.} With $g = \gD$, $U$ lies between 1.7 and 160 at every $\beta$:
  the tree-level PF amplitude violates unitarity everywhere. With $g = \gD\beta$ the bound
  holds only for $\beta < 0.19$--$0.25$. This region contains at most 2\% of the PF cross
  section at our benchmarks, except at $M = 1.4$~TeV and $\sqrt s = 3$~TeV, where it
  contains 5--24\%.
\end{itemize}
The coupling itself is not perturbative either: $\alpha_g\beta^2 < 1$ requires
$\beta < 2\sqrt\alpha = 0.17$.

The tree-level PF and spin-1 DY cross sections are therefore not controlled predictions:
higher orders can change them by large factors, in either direction.
This does not exclude the production of monopoles by photon fusion.
We therefore treat them as benchmark models, which is how the LHC
searches~\cite{MoEDAL:2019ort,MoEDAL:2023ost,ATLAS:2019wkg,ATLAS:2023esy} use them as well.
In the figures, results in the region $U > \tfrac12$ are marked.

\section{Event generation and validation}
\label{sec:generation}

\subsection{Collider benchmarks}

We consider three collider configurations:
\begin{itemize}
\item $\sqs = 3$~TeV with $1\,\abinv$: the first stage of the
  IMCC programme~\cite{InternationalMuonCollider:2024jyv,Palmer:2026nal};
\item $\sqs = 10$~TeV with $10\,\abinv$: its second
  stage~\cite{InternationalMuonCollider:2024jyv,Palmer:2026nal};
\item $\sqs = 7.6$~TeV with $10\,\abinv$: the implementation at CERN considered in
  Ref.~\cite{Arduini:2025hor}.
\end{itemize}
The interaction region is shielded by tungsten nozzles with an opening angle of about
$10^\circ$~\cite{Palmer:2026nal,MAIA:2025hzm}.
At parton level we therefore apply the polar-angle acceptance
$10^\circ < \theta < 170^\circ$ ($|\eta| < 2.44$) to each monopole in the analysis; the
events are generated without it.
At detector level (Sec.~\ref{sec:detector}) the nozzles are simulated explicitly.

\subsection{Monte Carlo setup}

Events are generated at leading order with MadGraph5\_aMC@NLO
v3.8.1~\cite{Alwall:2014hca,Frixione:2021zdp}.
We use the spin-0, $\tfrac12$ and 1 UFO models of Ref.~\cite{Baines:2018ltl}, with
three corrections.
\begin{enumerate}
\item The magnetic-moment input of the spin-$\tfrac12$ model is a dimensionful
  coefficient in GeV$^{-1}$.
  We set it to $-\kt/M$, so that the model reproduces the Drell--Yan cross section of
  Ref.~\cite{Baines:2018ltl} with $g_R = 2(1+2\kt)$.
\item The form-factor function returned a real number where the generated code expects
  a complex one.
  This produced unphysically large cross sections, and we corrected the type.
\item The $\beta$-dependent versions of the models do not compile in current MadGraph
  versions.
  We therefore use $g = \gD$ in the generation, and obtain the $\beta$-dependent
  coupling through the exact weight of Eq.~\eqref{eq:betaweight}.
\end{enumerate}

\paragraph{Drell--Yan.}
We generate $\mu^+\mu^- \to \gamma^* \to \MMbar$ with the leading-logarithmic
electron-type structure function for initial-state radiation (ISR) from the muons, as
implemented in Ref.~\cite{Frixione:2021zdp}, at the scale $Q = \sqs$.
Samples without ISR are kept as a reference.
ISR changes the cross section by a factor 0.59--1.26 over our mass range (0.57--1.22 for
$g = \gD\beta$).
It lowers the cross section near threshold, where radiation pushes $\hat s$ below
$4M^2$, and raises it at low mass.

\paragraph{Photon fusion.}
We generate $\gamma\gamma \to \MMbar$ with the photon flux of each muon beam in the
improved Weizs\"acker--Williams approximation~\cite{Budnev:1975poe,Frixione:1993yw}.
The maximum photon virtuality is set by the scale $Q = m_T$, the transverse mass of
the monopole.
We vary it by factors $\tfrac12$ and 2 to estimate the flux uncertainty.
These variations change the $\beta$-dependent cross section by $-12\%$ to $-25\%$ ($Q/2$)
and $+10\%$ to $+27\%$ ($2Q$).
The coupling $\beta$ of Eq.~\eqref{eq:gbeta} is computed from the invariant mass of the
photon pair, which is the correct variable in the equivalent-photon picture.

\paragraph{Samples.}
For each spin, mechanism and energy we generate:
\begin{itemize}
\item a cross-section grid of 11 masses with 5000 events each (3~TeV: 0.2--1.49~TeV;
  7.6~TeV: 0.4--3.78~TeV; 10~TeV: 0.5--4.95~TeV);
\item event samples of 50\,000 events at three benchmark masses per energy
  (0.5, 1.0, 1.4~TeV; 0.8, 2.0, 3.2~TeV; 1.0, 2.5, 4.0~TeV).
\end{itemize}
Together with the DY grid without ISR and the PF grids at the scales $Q/2$ and $2Q$, this
makes 495 grid points, plus 54 event samples, each generated with a fixed random seed.
MadGraph~3.8 keeps events whose weight exceeds the unweighting maximum, with a weight
larger than one.
All our results therefore use the event weights.
The effective sample size is at least 99\% of the number of events before the $\beta$
weight.
After the $\beta$ weight it is at least 24\,880 events for the PF samples and 48\,800 for
DY.
The statistical error of the $\beta$-dependent grid cross sections is below 0.6\% for DY
and below 1.6\% for PF.

\subsection{Validation}

No physics sample was generated before the following checks had passed.
\begin{enumerate}
\item[V1] $\gamma\gamma \to \MMbar$ at fixed $\sqrt{\hat s} = 13$~TeV, for
  $M = 1$--6~TeV and all three spins: against the analytic cross sections and against
  Table~1 of Ref.~\cite{Baines:2018ltl}.
\item[V2] Drell--Yan at fixed $\sqs = 13$~TeV: against the analytic formula and against
  Table~2 of Ref.~\cite{Baines:2018ltl}, after converting their quark charge factor.
\item[V3] $\mu^+\mu^- \to \MMbar$ at fixed $\sqs = 3$ and 10~TeV: against
  Eq.~\eqref{eq:dy} and its generalizations to $\kt \neq 0$ and spin 1.
\item[V4] $\gamma\gamma \to \MMbar$ for spin $\tfrac12$ with $\kt \neq 0$: against our own
  trace calculation from the Lagrangian; for spin 1 with $\kappa = 0$ and 2: against
  Eq.~(41) of Ref.~\cite{Baines:2018ltl}.
\item[V5] $\mu^+\mu^- \to \gamma\gamma \to \MMbar$ with the muon photon flux: against an
  independent numerical convolution of the flux with the $\gamma\gamma$ cross section.
\end{enumerate}
All 189 comparisons pass.
The median deviation is 0.04\%; the largest, 0.98\%, is against the published Table~1 of
Ref.~\cite{Baines:2018ltl}, whose entries are given to three digits.

The event weights were checked separately.
\begin{itemize}
\item The average weight reproduces the MadGraph cross section to $5\times10^{-4}$.
\item For DY without ISR, the $\beta$-weighted cross section agrees with the analytic
  $\beta$-dependent result to 0.2\% at all 99 grid points.
\item For PF, the $\beta^4$-weighted cross section agrees with a direct integration of
  the photon flux within 1.9\% at the 9 points tested, within the statistical tolerance.
\end{itemize}

\begin{figure*}[tbp]
  \centering
  \includegraphics[width=\fullfig]{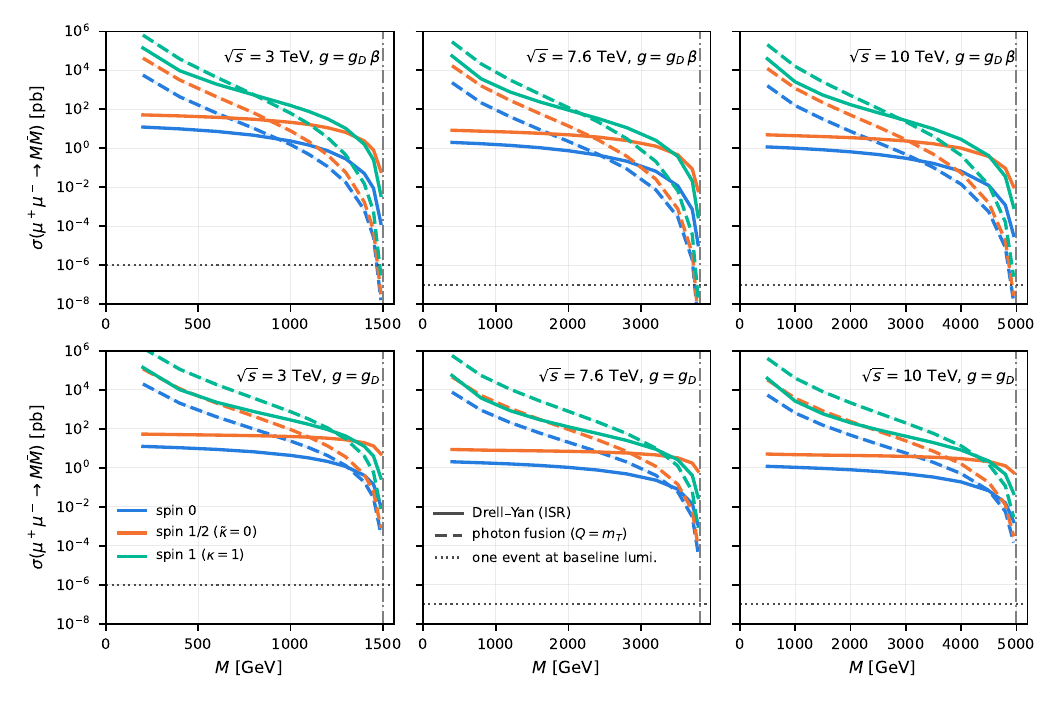}
  \caption{Monopole pair-production cross sections at $\sqs = 3$, 7.6 and 10~TeV (columns),
    for the $\beta$-dependent (top) and $\beta$-independent (bottom) coupling.
    Solid lines: Drell--Yan with ISR.
    Dashed lines: photon fusion with the muon photon flux at $Q = m_T$.
    The bands, mostly narrower than the lines, show the variation $Q \times \tfrac12$ to
    $Q \times 2$.
    The dotted line marks one produced pair at the baseline luminosity, and the
    dash-dotted line the kinematic limit $\sqs/2$.}
  \label{fig:xsec}
\end{figure*}

Figure~\ref{fig:xsec} shows the resulting cross sections.
For the $\beta$-dependent coupling PF dominates at low mass, by up to three orders of
magnitude for spin 0 and $\tfrac12$ and by a factor of about 5 for spin 1.
The $\beta^4$ weight then suppresses it strongly towards threshold, where DY dominates.
At the baseline luminosities, DY still produces more than 100 pairs at the highest grid
mass (10, 20 and 50~GeV below $\sqs/2$ at 3, 7.6 and 10~TeV), for every spin and both
couplings.
With the $\beta$-dependent coupling, PF produces about 20 to 1600 pairs at the
second-highest grid mass, and fewer than three at the highest.

\section{Spin determination at parton level}
\label{sec:parton}

\subsection{Kinematics}

A discovered monopole will appear as a pair of highly ionizing tracks.
Its spin is reflected in the angular distribution of the pair in its rest frame and, for
PF, in the distribution of the pair invariant mass.
For DY through a single photon, the polar-angle distribution is $\propto \sin^2\theta^*$
for spin 0.
For spin $\tfrac12$ it is $\propto 1 + \cos^2\theta^*$ in the relativistic limit and
becomes isotropic at threshold.
Our samples reproduce the corresponding values of $\langle|\cos\theta^*|\rangle$: $3/8$
for spin 0, and $9/16 \to 1/2$ for spin $\tfrac12$ as $\beta \to 0$.
For spin 1 with $\kappa = 1$, $\langle|\cos\theta^*|\rangle$ lies between 0.40 and 0.49.
The PF angular distributions are broader and more forward, in particular for spin 1.
Within the $10^\circ$ acceptance we keep 96--100\% of the DY pairs and 76--98\% of the
PF pairs.

\subsection{The optimal test}

Let $x$ denote the full parton-level final state of an event.
Under a spin hypothesis $h$, the normalized event density is
\begin{equation}
  p_h(x) = \frac{\mathcal F(x)\,\Phi(x)\,B(x)\,|\mathcal M_h(x)|^2}{\sigma_h\,\varepsilon_h}\,
  \Theta_{\rm acc}(x),
\end{equation}
where $\mathcal F$ is the ISR or photon luminosity, $\Phi$ the phase space, $B = \beta^{2k}$
or 1 the coupling factor, and $\varepsilon_h$ the acceptance of $\Theta_{\rm acc}$.
Only $|\mathcal M_h|^2$, $\sigma_h$ and $\varepsilon_h$ depend on the spin.
The likelihood ratio of two hypotheses $A$ and $B$ is therefore known exactly:
\begin{equation}
  r_{AB}(x) = \frac{p_A(x)}{p_B(x)}
  = \frac{|\mathcal M_A(x)|^2\,\sigma_B\,\varepsilon_B}{|\mathcal M_B(x)|^2\,\sigma_A\,\varepsilon_A}.
  \label{eq:lr}
\end{equation}
By the Neyman--Pearson lemma~\cite{Neyman:1933wgr}, no other statistic built from $x$
can separate $A$ from $B$ better.
In particular, no classifier can do better, however it is trained.
We evaluate $|\mathcal M_h|^2$ for every generated event with the MadGraph standalone
code of each model.
Integrated over the angles, it reproduces the analytic cross sections to $10^{-8}$.
The normalizations $\sigma_h\varepsilon_h$ are obtained from the event samples by bridge
sampling~\cite{Meng:1996}, which uses the events of both hypotheses.
As a closure test, we check that $\mathrm E_B[r_{AB}] = 1$ in every case.
This tests the matrix elements, the normalizations, the weights and the mapping of the
momenta together.
It passes for all 432 combinations of spin pair, benchmark point, coupling scheme and
acceptance.
The largest pull is 3.1, as expected for 432 cases.

For $N$ events from the true hypothesis $A$, the test statistic is
$T = \sum_{i=1}^N \ln r_{AB}(x_i)$.
We quote $\Nfive$, the number of events for which the median of $T$ under $A$ excludes
$B$ with a one-sided $p$-value of $2.87\times10^{-7}$.
The tail probability under $B$ follows from the exact cumulant-generating function
$K_B(t) = N\ln\mathrm E_A[r^{\,t-1}]$, evaluated with the $A$ sample, using the
Lugannani--Rice saddle-point formula~\cite{Lugannani:1980}.
The median of $T$ under $A$ is obtained with pseudo-experiments for $N \le 200$ and
with a Cornish--Fisher expansion above.
For the 108 cases with $g = \gD\beta$ and the acceptance cut, pseudo-experiments at the
$3\sigma$ point reproduce $Z = 3$ within $0.33\sigma$.
The luminosity needed is $\Lfive = \Nfive/(\sigma_A\varepsilon_A)$; it assumes the
tree-level cross section.
We use only the shapes, not the rates, because the overall normalization of the cross
section is not predicted for a non-perturbative coupling.

\subsection{Results}

The information per event is small.
The area under the ROC curve of $\ln r$ lies between 0.52 and 0.75, and the
Kullback--Leibler divergence between hypotheses is $10^{-3}$--$0.6$.
At the two lower benchmark masses of each energy, 20--450 events separate any two spins
at $5\sigma$.
At the highest benchmark mass DY needs up to 1200 events, for spin 1 against
spin $\tfrac12$.
PF needs 700--1400 events at 7.6 and 10~TeV, and 3000--7000 events at 3~TeV.
The production rates are large, however.
For the $\beta$-dependent coupling, $\Lfive$ is far below the baseline luminosity at
every benchmark point, with one exception: PF alone at $\sqs = 3$~TeV and $M = 1.4$~TeV,
where it ranges from 0.3 to 10 times the baseline.

\begin{figure*}[tbp]
  \centering
  \includegraphics[width=0.85\fullfig]{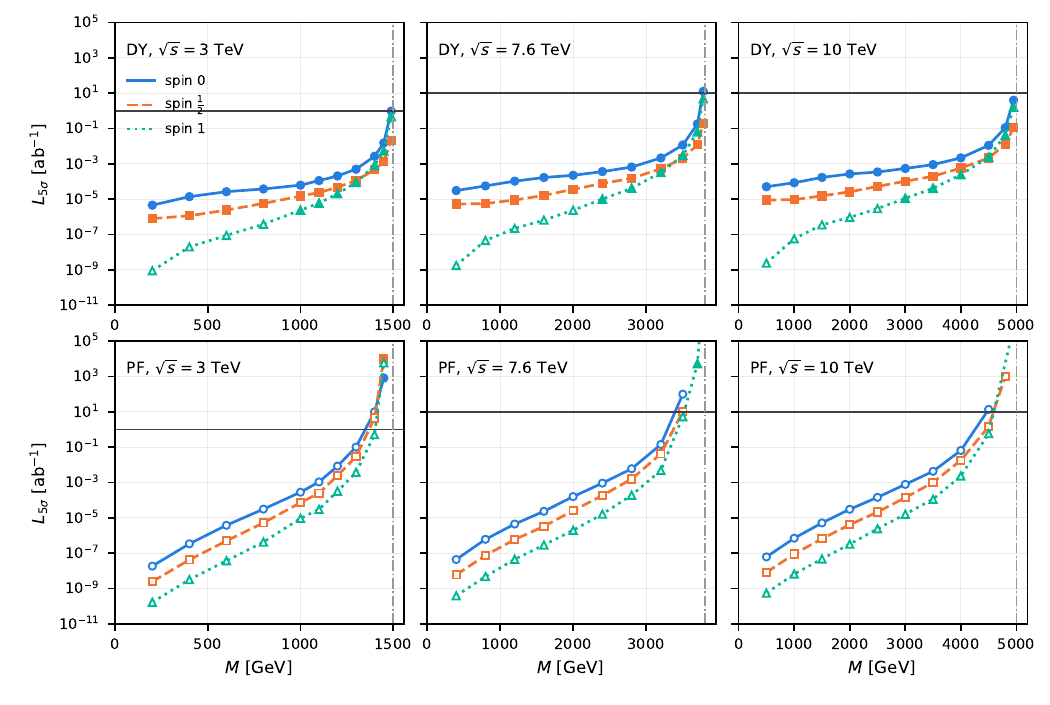}
  \caption{Luminosity needed to determine the spin at $5\sigma$ (median) at parton level,
  against the least favourable alternative spin, for DY (top) and PF (bottom) alone,
  $g = \gD\beta$, $10^\circ < \theta < 170^\circ$.
  Horizontal lines: baseline luminosity; dash-dotted lines: kinematic limit $\sqs/2$.
  Open markers: more than half of the cross section of the true-spin sample lies where
  tree-level unitarity is violated ($U > \tfrac12$, Sec.~\ref{sec:unitarity}).}
  \label{fig:spinreach}
\end{figure*}

Figure~\ref{fig:spinreach} shows $\Lfive$ for the least favourable alternative spin as a
function of the mass, computed from the cross-section grid.
DY alone determines the spin up to the highest grid mass, 10--50~GeV below the kinematic
limit, at all three energies and for both couplings, with one exception: spin~0 with
$g = \gD\beta$ at 7.6~TeV, which reaches 3775~GeV.
PF alone reaches 1350--1400, 3400--3520 and 4470--4590~GeV at 3, 7.6 and 10~TeV for
$g = \gD\beta$, and 1450--1460, 3560--3580 and 4610--4830~GeV for $g = \gD$.
At parton level the number of events therefore never limits the spin determination.

The open markers in Fig.~\ref{fig:spinreach} show where more than half of the cross
section of the true-spin sample lies in the region $U > \tfrac12$ of
Sec.~\ref{sec:unitarity}.
The spin-0 versus spin-$\tfrac12$ test in DY lies entirely in the region where the tree-level
amplitudes respect unitarity, at every mass and energy.
This is our main result: if a monopole is found in DY, its spin, 0 or $\tfrac12$, can be
established with 40--100 events at our benchmark masses (60--100 if the true spin is 0).
Tests involving spin 1, and all PF results, rely on tree-level shapes outside that region.
They show what the angular information can do in these benchmark models, but they are
not controlled predictions.
For spin-1 DY more than half of the cross section lies there up to $M = 0.8$, 2.0 and
2.5~TeV at the three energies for $g = \gD\beta$, and up to 0.8, 2.4 and 3.0~TeV for
$g = \gD$;
for PF with $g = \gD\beta$ this holds at all masses except the one or two highest grid
masses, within 4\% of the kinematic limit, where $\beta$ is small; for PF with $g = \gD$
it holds at all masses.

\subsection{Shape uncertainties}

The two leading uncertainties of the event shapes are the scale of the photon flux in PF
and the modelling of ISR in DY.
For PF we reweight each event exactly to the flux at $Q = \xi m_T$, with
$\tfrac12 \le \xi \le 2$.
This reproduces the MadGraph cross sections at $\xi = \tfrac12$ and 2 to 1\% (198 points),
and the MadGraph distributions in 594 comparisons with an rms pull of 1.00.
For DY we vary the leading-logarithmic exponent of the ISR density by $\pm7\%$, which
corresponds to varying its scale between $s/4$ and $4s$.

We treat each variation as a nuisance parameter, free under both hypotheses.
We compute the Kullback--Leibler divergence minimized over the nuisance of the alternative
hypothesis, at the worst value of the nuisance of the true one.
Its ratio to the nominal divergence measures the information that survives.
This fraction is 0.83--1.00 for DY and 0.87--1.00 for PF.
The one exception is PF at 3~TeV and $M = 1.4$~TeV, where it is as low as 0.63; this point is
dominated by DY anyway.
$\Nfive$ thus grows by at most a factor 1.2 (DY) and 1.6 (PF), and the spin reach is
essentially unchanged.

\section{Detector simulation}
\label{sec:detector}

\subsection{Monopole signature}

A monopole moving with velocity $\beta$ through matter acts on atomic electrons like an
electric charge $\gD\beta$, so the $1/\beta^2$ rise of the Bethe formula is cancelled.
Its energy loss is given by the formula of Ahlen~\cite{Ahlen:1978jy,Ahlen:1980xr}:
\begin{equation}
  \begin{split}
  -\frac{dE}{dx} = K\,\frac{Z}{A}\,\rho\,\Big(\frac{g}{e}\Big)^{2}
  \Big[&\ln\frac{2 m_e c^2 \beta^2\gamma^2}{I} \\
  &+ \frac{K(|g|)}{2} - \frac{1}{2} - \frac{\delta}{2} - B(|g|)\Big],
  \end{split}
  \label{eq:ahlen}
\end{equation}
where $K = 4\pi N_A r_e^2 m_e c^2$, $I$ is the mean excitation energy, $\delta$ is the
density-effect correction~\cite{Sternheimer:1971zz,Sternheimer:1983mb}, and $K(|g|)$ and
$B(|g|)$ are the Kazama--Yang--Goldhaber and Bloch corrections ($0.406$ and $0.248$ for
$g = \gD$).
Equation~\eqref{eq:ahlen} holds for $\beta \gtrsim 0.1$.
For $\beta < 0.01$ we use the stopping power of slow monopoles in a free-electron gas
from Ref.~\cite{Ahlen:1982mx}, and we interpolate between the two regions as Geant4 does.
In silicon the energy loss of a Dirac monopole is 0.6~GeV/mm at $\beta = 0.1$ and
1.6~GeV/mm at $\beta = 0.9$.
This is about $2\times10^3$ and $6\times10^3$ times the most probable loss of a
minimum-ionizing particle (MIP), $0.28$~MeV/mm.
Even at $\beta = 0.01$ the loss is still 160~MIP.
A Dirac monopole is therefore a highly ionizing particle (HIP) at every velocity, although
its energy loss falls by an order of magnitude between $\beta = 0.1$ and 0.01.
It also stops quickly: TeV-mass monopoles produced at a muon collider do not leave the
calorimeters.

The magnetic field bends a monopole along the field lines rather than around them.
In the solenoidal field of a collider detector, a monopole is therefore accelerated or
decelerated along the beam axis, and its trajectory projected on the transverse plane is
a straight line.

\subsection{The Geant4 model}

We simulate the detector with Geant4~11.5.0~\cite{GEANT4:2002zbu,Allison:2006ve,Allison:2016lfl},
using the FTFP\_BERT physics list and the monopole classes of the Geant4 example
\texttt{exoticphysics/monopole}.
These classes provide the monopole transport in a magnetic field and its ionization
energy loss.
We made three changes to them.
\begin{enumerate}
\item Monopoles and anti-monopoles are both defined, with magnetic charges $\pm\gD$.
\item In Geant4~11.5 the density effect enters the energy loss as $-\delta$ rather than
  the $-\delta/2$ of Eq.~\eqref{eq:ahlen}~\cite{Ahlen:1980xr,Milton:2006cp}.
  As a result its $dE/dx$ is low by 1--4\% in silicon at $\beta = 0.9$--0.99, and by up to
  7\% in beryllium and copper.
  We use $-\delta/2$, and keep the original as a systematic variation.
\item A static low-velocity cache was deleted twice when two monopole species were
  present; we made it per instance.
\end{enumerate}
We checked the resulting stopping power against an independent implementation of
Eq.~\eqref{eq:ahlen} in Si, Be, Al and Cu.
It agrees to $5\times10^{-4}$ for $\beta \ge 0.1$, and to $4\times10^{-5}$ with the
low-velocity formula for $\beta < 0.01$.

The geometry is that of the MAIA detector concept~\cite{MAIA:2025hzm}.
It is taken from the DD4hep~\cite{Frank:2014zya} description \texttt{MAIA\_v0} in the
Key4hep~\cite{Key4hep:2023nmr} geometry repository:
\begin{itemize}
\item a beryllium beam pipe and tungsten nozzles with a $10^\circ$ opening angle;
\item an all-silicon tracker, with a vertex detector (5 barrel layers and 4 double disks
  per side), an inner tracker (3 barrel layers and 7 disks per side) and an outer tracker
  (3 barrel layers and 4 disks per side);
\item a superconducting solenoid with inner radius 1.5~m;
\item a silicon--tungsten electromagnetic calorimeter (ECal) of 50 layers, outside the
  solenoid;
\item a steel--scintillator hadron calorimeter (HCal) of 75 layers;
\item an iron return yoke.
\end{itemize}
Staves and modules are replaced by full cylinders and disks of the same material
composition, and the twelve-sided calorimeters by cylinders of the same radii.
None of the 3412 volumes overlaps.
The field is the analytic MAIA map: $B_z = 5$~T inside the solenoid ($r < 1.678$~m),
$-0.937$~T in the calorimeter region ($1.678 < r < 4.114$~m), and zero for
$|z| > 2.31$~m.
The primary vertex is smeared along the beam with the bunch lengths of the collider
parameters, $\sigma_z = 5$~mm at 3~TeV and 1.5~mm at
10~TeV~\cite{Accettura:2023ked,InternationalMuonCollider:2024jyv}; we assume 1.5~mm also
at 7.6~TeV.

Two settings keep the simulation affordable without changing the monopole observables.
First, secondaries below 10~MeV that are created in, or enter, a gas volume are stopped
there and deposit their energy.
Without this, $\delta$ electrons curling in the 5~T field take most of the CPU time.
Second, a monopole that has slowed to $\beta < 0.01$ is stopped in a material where its
energy loss exceeds the magnetic force $\gD|B|$.
Geant4 has no model for the binding of a monopole to matter.
Without this rule, a monopole slowed to $\beta \sim 10^{-3}$ would drift along the field
for microseconds.
We checked event by event that the deposited plus escaping energy equals the initial
kinetic energy plus the work done by the field, to $10^{-3}$.

\subsection{Response map}

A full simulation of every event in every sample would be very expensive in CPU time.
Instead, we simulate single monopoles and build a response map.
\begin{enumerate}
\item For each of 27 masses we simulate 16\,000 monopoles with $\log\beta\gamma$ and
  $\eta$ uniform ($0.005 < \beta\gamma$, $\beta < 0.99$, $|\eta| < 2.6$).
\item We add a further 16\,000 or 32\,000 monopoles drawn from the kinematics of the
  generated events.
  The events used for this are not the ones used in the validation below.
\item Each monopole of a generated event is assigned the response of its nearest
  neighbour in $(\log\beta\gamma/0.05,\ \eta/0.1)$ at the same mass.
\item The response is rotated in $\phi$ and shifted in $z$ to the event vertex.
  Its hit times are corrected to first order for the small difference in $\beta$.
\end{enumerate}
The response includes the hits, times and energy deposits in every sensitive layer, the
stopping point and the calorimeter energies.
An anti-monopole at $(\beta,\eta)$ behaves like a monopole at $(\beta,-\eta)$ with
$z \to -z$, since magnetic charge is odd under this reflection while $B_z$ is even.

We validated the map against full Geant4 simulations of 20\,000 complete events in each of
three spin-$\tfrac12$ samples, chosen to cover the range of monopole velocities (the map is
built from single monopoles and does not depend on the spin):
\begin{itemize}
\item DY at 10~TeV with $M = 1$~TeV (fast);
\item PF at 10~TeV with $M = 1$~TeV (broad velocity spectrum);
\item PF at 3~TeV with $M = 1.4$~TeV (slow).
\end{itemize}
The statistical errors account for the reuse of single simulations in the map.
In units of independent monopoles, the map sample sizes are 4700, 7100 and 7900.
The validation shows the following.
\begin{itemize}
\item The hit efficiency of each of the 30 tracker layers agrees within 0.0021 in absolute
  terms (largest pull 0.3).
\item The fraction of monopoles with at least four in-time tracker hits agrees to
  $4\times10^{-4}$.
\item Comparing each monopole with itself, the same stopping volume is found for
  98.6--99.9\% of the monopoles.
\item The stopping point is unbiased (median shifts below 0.1~mm), with a spread (68\%) of
  5--14~mm in $z$ and 2--6~mm in $r$.
\item The ECal and HCal energy distributions and the hit-time distributions agree
  (Kolmogorov--Smirnov $p > 0.79$).
\end{itemize}
The only distribution that differs is the $z$ coordinate of the stopping point in the two
PF samples.
There the sharp front face of the ECal endcap is smeared by this spread.
No observable used below depends on it.
We then applied the map to all 54 event samples and to the 198 samples of the
cross-section grid.

\section{Selection and detection efficiency}
\label{sec:efficiency}

\subsection{Candidate definition}

We define a monopole candidate from the tracker alone.
A tracker hit is called a HIP hit if the energy deposited by the monopole per unit path
length in the sensor exceeds 100 times the most probable value for a MIP in silicon,
$0.28$~MeV/mm.
The selection only needs to know that a deposit is above the threshold, not its size.
A readout that saturates well below these deposits must therefore still flag them, for
example through the time over threshold or the cluster size; like the delayed readout
discussed below, this is a requirement on the detector design.
A candidate is a monopole with HIP hits on at least four distinct tracker layers, each
inside the readout time window.
An event is selected if it contains at least one candidate; the efficiency of this
selection is $\varepsilon_1$.
We also quote $\varepsilon_2$, the probability that both monopoles are candidates, which
is needed to measure the full event kinematics.
All efficiencies are given with respect to all produced pairs.
Their errors include the statistical uncertainties of the event samples and of the
response map, with the reuse of single simulations taken into account.

The MAIA tracker is designed to accept hits within $[-3\sigma_t,+5\sigma_t]$ of the
arrival time $|\mathbf x|/c$ of a particle moving at the speed of light from the
interaction point.
The time resolution is $\sigma_t = 30$~ps in the vertex detector and 60~ps in the inner
and outer trackers~\cite{MAIA:2025hzm}.
This narrow window is the main defence of the tracker against the out-of-time BIB; the
tight selection of Sec.~\ref{sec:bib} does not rely on it.
A monopole with $\beta = 0.5$ reaches the fourth vertex layer, at $r = 74$~mm, 0.25~ns
later than a particle with $\beta = 1$, outside the $+5\sigma_t = 0.15$~ns limit.
Four in-time layers require roughly $\beta \gtrsim 0.6$.
We call this the standard window.
We also consider a delayed readout that keeps hits in $[-3\sigma_t, T_{\max}]$, with
$T_{\max}$ between 0.5 and 50~ns, and take $T_{\max} = 25$~ns as our benchmark.

\subsection{Results}

\begin{figure*}[tbp]
  \centering
  \includegraphics[width=\fullfig]{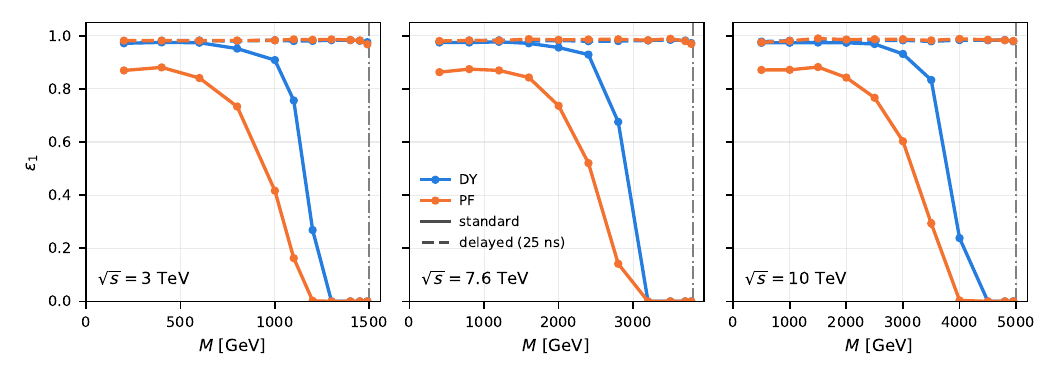}
  \caption{Probability $\varepsilon_1$ to find at least one monopole candidate, as a function of the
    monopole mass, for spin $\tfrac12$ and the $\beta$-dependent coupling.
    Solid lines: standard MAIA tracker time window.
    Dashed lines: delayed readout with $T_{\max} = 25$~ns.
    The dash-dotted line marks the kinematic limit.}
  \label{fig:effmass}
\end{figure*}

Figure~\ref{fig:effmass} and Table~\ref{tab:eff} show the results for the
$\beta$-dependent coupling.
With the standard window, the DY efficiency drops above $M \approx 0.7\,\sqs/2$ and
vanishes by $M \approx 0.85$--$0.9\,\sqs/2$.
The PF efficiency starts to fall at $M \approx 0.5\,\sqs/2$ and vanishes by
$M \approx 0.8\,\sqs/2$.
Even at the lowest masses PF loses 13\% of the events, because the photon flux produces
many pairs with a small invariant mass, close to their threshold.
For example, at $\sqs = 3$~TeV and $M = 1$~TeV, only 42\% of the PF events contain a
candidate within the standard window.
A muon collider would therefore lose a heavy monopole even if it were produced copiously.
These standard-window efficiencies use the true hit times.
Smearing the times with $\sigma_t$ changes $\varepsilon_1$ by at most 0.014 where it
exceeds 0.8, but by up to 0.15 near the high-mass edge (Sec.~\ref{sec:detsyst}).

The delayed readout recovers these events.
\begin{itemize}
\item With $T_{\max} = 2$~ns, the selection loses at most 2.4\% of the events kept
  without any time limit.
\item With $T_{\max} = 10$~ns it loses at most 0.15\%.
\item With $T_{\max} = 25$~ns it loses at most 0.04\%, in every benchmark sample and for
  both couplings.
\end{itemize}
For the $\beta$-independent coupling, where slow PF monopoles are not suppressed by
$\beta^4$, the corresponding losses are 14\% at 2~ns and 0.4\% at 10~ns.
On the cross-section grid the 25~ns window loses at most 0.9\%, at the highest grid mass
at 7.6~TeV.
With the delayed readout, $\varepsilon_1$ lies between 0.93 and 1.00 in the benchmark
samples, and between 0.90 and 1.00 on the grid.
The remaining loss is geometric: it comes from monopoles emitted into the nozzle cones,
and is largest for the forward-peaked PF spin-1 events.
The efficiency for both monopoles, $\varepsilon_2$, is 0.77--1.00 with the delayed readout
in the benchmark samples (0.58--1.00 on the grid).

\begin{table}[tbp]
  \caption{Selection efficiency for spin $\tfrac12$ ($\kt = 0$) and the
    $\beta$-dependent coupling.
    $\varepsilon_1$: at least one candidate; $\varepsilon_2$: both monopoles.
    ``Std'': standard MAIA time window; ``25~ns'': delayed readout with $T_{\max} = 25$~ns.
    The last column gives the range of $\varepsilon_1$(25~ns) over the three spins.
    Statistical errors are 0.001--0.010.}
  \label{tab:eff}
  \centering
  \begin{ruledtabular}
  \begin{tabular}{llrcccc}
    $\sqs$ & Proc. & $M$ & $\varepsilon_1$ & $\varepsilon_1$ & $\varepsilon_2$ & $\varepsilon_1$(25 ns) \\
    {[TeV]} & & [GeV] & std & 25 ns & 25 ns & all spins \\
    \hline
    3   & DY & 500  & 0.974 & 0.980 & 0.975 & 0.980--1.000 \\
        &    & 1000 & 0.908 & 0.983 & 0.981 & 0.983--1.000 \\
        &    & 1400 & 0.000 & 0.984 & 0.983 & 0.984--1.000 \\
        & PF & 500  & 0.870 & 0.981 & 0.937 & 0.954--0.987 \\
        &    & 1000 & 0.418 & 0.985 & 0.974 & 0.973--0.985 \\
        &    & 1400 & 0.000 & 0.985 & 0.982 & 0.983--0.985 \\
    \hline
    7.6 & DY & 800  & 0.972 & 0.980 & 0.967 & 0.980--1.000 \\
        &    & 2000 & 0.953 & 0.982 & 0.979 & 0.982--1.000 \\
        &    & 3200 & 0.000 & 0.985 & 0.984 & 0.985--1.000 \\
        & PF & 800  & 0.877 & 0.983 & 0.897 & 0.937--0.992 \\
        &    & 2000 & 0.736 & 0.985 & 0.965 & 0.968--0.987 \\
        &    & 3200 & 0.000 & 0.987 & 0.982 & 0.981--0.987 \\
    \hline
    10  & DY & 1000 & 0.973 & 0.981 & 0.966 & 0.981--1.000 \\
        &    & 2500 & 0.967 & 0.982 & 0.978 & 0.982--1.000 \\
        &    & 4000 & 0.244 & 0.984 & 0.983 & 0.984--1.000 \\
        & PF & 1000 & 0.873 & 0.982 & 0.888 & 0.934--0.991 \\
        &    & 2500 & 0.769 & 0.985 & 0.963 & 0.966--0.985 \\
        &    & 4000 & 0.001 & 0.986 & 0.979 & 0.980--0.986 \\
  \end{tabular}
  \end{ruledtabular}
\end{table}

The result hardly depends on the HIP threshold.
Changing it from 100 to 30 or 300 MIP changes $\varepsilon_1$ by at most 0.0011, at every
mass and for every window.
At 1000 MIP the efficiency drops by up to 12\% at the highest grid mass, mostly in PF, and
by less than 2\% at every other mass.
There the monopoles reach the tracker very slowly and some stop inside it.
Of the 61 million monopole tracker hits in our samples, only 156 are below 100 MIP.
All of them come from monopoles with $\beta < 0.09$ that stop inside a sensor.

Fewer than $3\times10^{-4}$ of the monopoles leave the detector.
In MAIA the solenoid lies between the tracker and the ECal, and it is the first thick
absorber on the way out.
\begin{itemize}
\item Fast monopoles cross it and stop in the calorimeters.
  For DY at $\sqs = 10$~TeV and $M = 1$~TeV, 93--99\% stop in the HCal for
  $g = \gD\beta$.
\item Monopoles with a few hundred GeV of kinetic energy stop in the coil.
  For DY at $\sqs = 3$~TeV and $M = 1$~TeV, about half of them do.
\item Slow monopoles close to threshold are pulled along the beam axis by the 5~T field,
  gaining energy from it, and stop in the ECal endcaps.
  This is the case for 98\% of them in PF at $\sqs = 3$~TeV and $M = 1.4$~TeV; the rest
  enter the nozzles.
\end{itemize}
Between 0 and 15\% of the monopoles in the benchmark samples enter the nozzles; the
fraction is largest for PF spin~1, and reaches a third in PF at the edges of the grid.

\paragraph{Beam-induced background.}
Electrons, muons and fast hadrons deposit about one MIP, and a single Standard-Model particle
crossing a sensor deposits 100~MIP only when it is slow and about to stop.
The BIB, however, contains several $10^8$ particles per bunch crossing~\cite{Collamati:2021sbv},
and nuclear interactions in the silicon can leave large local deposits.
Section~\ref{sec:bib} shows with a simulation of the BIB that the candidate definition above
does not suppress it, and estimates the reach with a tighter selection.

\section{Systematic uncertainties and discovery reach}
\label{sec:reach}

\subsection{Detector-level systematic uncertainties}
\label{sec:detsyst}

\paragraph{Energy loss.}
The monopole energy loss is the least certain input of the simulation.
We repeat the full Geant4 simulation of three validation samples (DY and PF at
$\sqs = 10$~TeV with $M = 1$~TeV, and PF at $\sqs = 3$~TeV with $M = 1.4$~TeV; spin
$\tfrac12$, $2\times10^4$ events each) with three variations: the density-effect term of
the stock Geant4 model ($-\delta$ instead of Ahlen's $-\delta/2$), and the restricted
energy loss scaled by 0.8 and by 1.2.
The same generated events are used in every variation.
None of them changes the selection: $\varepsilon_1$ and $\varepsilon_2$ move by at most
0.0004, in both windows and for both couplings, while their statistical errors are
0.001--0.005.
The variations do change where the monopoles stop.
For PF at 10~TeV, the fraction that stops in the HCal goes from 0.29 to 0.38 when the
energy loss is reduced by 20\%, and to 0.22 when it is increased by 20\%; the rest stop
earlier, in the coil and the ECal.
The reconstructed observables of the candidates (Sec.~\ref{sec:ml}) hardly move.
The only statistically significant shift is in the measured velocity of the slowest sample, PF at 3~TeV and
$M = 1.4$~TeV, whose mean changes from 0.301 to 0.303 and 0.299; this is 2\% of the width
of its distribution.
The stock density term changes nothing within the statistical errors.

\paragraph{Timing, hit efficiency and layer requirement.}
We vary the tracker response on all 54 samples, using the same events as the nominal
selection, so that the differences are free of sample fluctuations.
We smear the hit times with the MAIA resolution $\sigma_t$, and with $2\sigma_t$ either in
the nominal window or in a window scaled to $[-6\sigma_t, +10\sigma_t]$; we remove each
tracker hit with a probability of 5\%; and we require at least three or five layers
instead of four.

With the delayed readout, none of these variations changes $\varepsilon_1$ by more than
0.0022, i.e., by 0.2\%.
Almost all monopole hits arrive well inside the 25~ns window (Sec.~\ref{sec:efficiency}),
and a candidate has on average about 12 layers with HIP hits, far more than the four
required.

The standard window behaves very differently.
Its efficiency is set by how many slow monopoles fall just inside the $+5\sigma_t$ edge,
and every variation moves that edge.
Where $\varepsilon_1 > 0.8$ the changes stay below 0.03, except for the five-layer
requirement (up to 0.07) and the degraded resolution with the scaled window (up to 0.09).
Near the high-mass edge they are large.
Smearing with the nominal resolution raises $\varepsilon_1$ for DY at 10~TeV and
$M = 4$~TeV from 0.39 to 0.53 (spin 0), and requiring five layers lowers it to zero.
With $2\sigma_t$ and the scaled window, $\varepsilon_1$ for DY at 7.6~TeV and $M = 3.2$~TeV
rises from 0 to 0.96.
We take the largest relative change among the points with $\varepsilon_1 > 0.5$ as the
uncertainty: 41\% for the standard window and 0.22\% for the delayed readout.
The three-layer variant is quoted for information only: it changes the definition of a
candidate, not the detector.
The standard-window results of this paper are therefore only indicative: the mass at which
the standard-window efficiency falls is set by the timing assumptions.
With a delayed readout the question does not arise.

\subsection{Discovery reach}
\label{sec:discovery}

DY and PF give the same signature, so their rates add.
The expected number of selected events at integrated luminosity $L$ is
$s = L \sum_c \sigma_c\,\varepsilon_{1,c}$, with $c = $~DY, PF, the cross sections of the
grid of Sec.~\ref{sec:generation} and the efficiencies of Sec.~\ref{sec:efficiency}.
A Standard-Model particle deposits 100 times the MIP value only when it is very slow,
$\beta \lesssim 0.1$; a proton then has less than about 5~MeV of kinetic energy and stops
within a fraction of a millimetre of silicon.
No such particle crosses four tracker layers.
The BIB can fake candidates; Sec.~\ref{sec:bib} gives the reach with a selection that
suppresses it.
In this section we ignore the BIB and take a negligible background, $b = 0.1$ events in
the whole data set, and also show $b = 1$; this is the reach of an ideal, background-free
selection.
For a $5\sigma$ observation we require a median Asimov significance~\cite{Cowan:2010js}
\begin{equation}
  Z_A = \sqrt{2\left[(s+b)\ln(1+s/b) - s\right]} = 5,
\end{equation}
which needs $s = 4.3$ events for $b = 0.1$ and $s = 8.3$ for $b = 1$.
For a 95\% CL exclusion with no observed event we require $s = 3$.
The mass reach at a given luminosity is the largest mass at which $s$ reaches the required
value, interpolated logarithmically between grid masses.
We vary the rate by the uncertainties of Sec.~\ref{sec:parton} and above: the photon-flux
scale for PF ($\tfrac12 m_T$ to $2m_T$), the ISR exponent for DY ($\pm7\%$), and the
efficiency uncertainty of the window, added in quadrature.

\begin{figure*}[tbp]
  \centering
  \includegraphics[width=\fullfig]{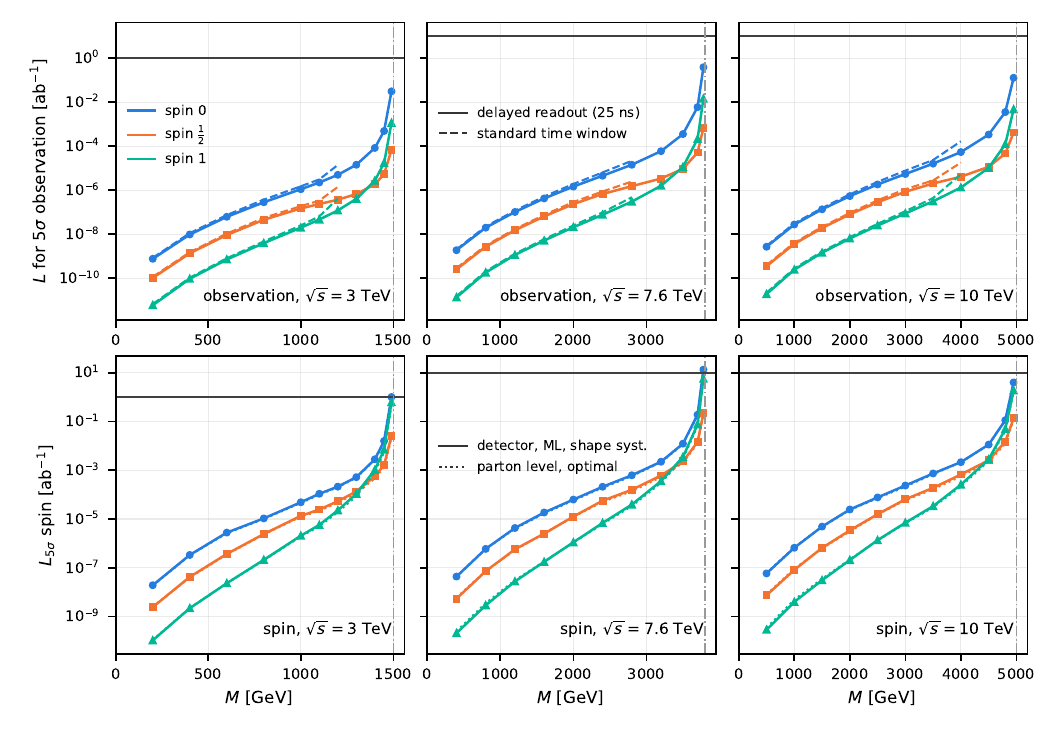}
  \caption{Top: luminosity needed for a $5\sigma$ observation (median, expected background
    0.1 events) as a function of the monopole mass, DY and PF combined, after the
    detector selection, ignoring the BIB (see Sec.~\ref{sec:bib}), for $g = \gD\beta$.
    Solid lines: delayed readout ($T_{\max} = 25$~ns), with the rate uncertainty as a shaded band (at most a factor 1.5 wide, barely
    visible on this scale);
    dashed lines: standard time window.
    Bottom: luminosity needed to determine the spin at $5\sigma$ against the least favourable
    alternative, DY and PF combined, with the detector selection, the DNN classifier
    and the shape uncertainties (solid), compared with the optimal parton-level result of
    Sec.~\ref{sec:parton} (dotted).
    Horizontal lines: baseline luminosity; dash-dotted lines: kinematic limit $\sqs/2$.}
  \label{fig:detreach}
\end{figure*}

The top row of Fig.~\ref{fig:detreach} shows the luminosity needed for a $5\sigma$
observation as a function of the mass.
With the delayed readout every case reaches the highest grid mass, 10--50~GeV below the
kinematic limit, at the baseline luminosity: 1490, 3780 and 4950~GeV at 3, 7.6 and
10~TeV.
This holds for all three spins and both couplings, for exclusion as well as observation,
with $b = 1$, and with the rate lowered by its uncertainty.
The margin is large.
In the least favourable case, spin~0 with $g = \gD\beta$ at 7.6~TeV, the highest grid mass
still gives a $5\sigma$ observation with an expected background of 370 events in the whole
data set, with the rate lowered by its uncertainty.
In every other case the tolerated background exceeds 590 events, and for spin $\tfrac12$
it exceeds $10^8$.
The hardest case is spin~0 with the $\beta$-dependent coupling, which has the smallest
cross section.
Even there, the highest grid mass needs only 0.031, 0.38 and 0.13~$\abinv$, i.e., 3, 4 and
1\% of the baseline luminosity.
With only $1~\mathrm{fb}^{-1}$ and $g = \gD\beta$, spin-0 monopoles are observed up to 1460, 3570 and
4640~GeV, spin-1 monopoles up to 1490, 3730 and 4890~GeV, and spin-$\tfrac12$ monopoles up
to the highest grid mass.
With the $\beta$-independent coupling the luminosity needed at the highest grid mass is
50--100 times smaller.

With the standard window the reach stops where the efficiency vanishes, between 1200 and
1300~GeV at 3~TeV, 2800 and 3200~GeV at 7.6~TeV, and 4000 and 4500~GeV at 10~TeV,
whatever the luminosity.
The upper 10--26\% of the accessible mass range is therefore lost.
As shown in Sec.~\ref{sec:detsyst}, the exact position of this edge depends on the timing
assumptions.

\section{Spin determination after the detector selection}
\label{sec:spindet}

\subsection{Optimal test on the selected events}
\label{sec:spindetopt}

The selection of Sec.~\ref{sec:efficiency} depends on the monopole velocity and
direction, and therefore differently on each spin hypothesis.
We repeat the optimal test of Sec.~\ref{sec:parton} on the selected events.
The likelihood ratio of Eq.~\eqref{eq:lr} keeps its form, with $\varepsilon_h$ now the
selection efficiency of hypothesis $h$.
The per-event selection probability is common to all hypotheses and cancels.
The closure test $\mathrm E_B[r_{AB}] = 1$ passes on the selected events in all 588
cases.

We compare three selections with the parton-level result of Sec.~\ref{sec:parton}:
at least one candidate with the standard readout window (std1), at least one candidate with
the delayed window (del1), and both monopoles as candidates with the delayed window (del2).
In each case the test uses the true kinematics of the selected events, so it gives the
best result that any analysis of these events can reach.
Table~\ref{tab:spindet} summarizes the ratio of $\Nfive$ to its parton-level value over
the 108 benchmark cases (six ordered spin pairs, two mechanisms, nine masses) of each
coupling scheme.

\begin{table}[tbp]
  \caption{Ratio of $\Nfive$ after the detector selection to its parton-level value, over
  the 108 benchmark cases of each coupling scheme (median and range over the resolved
  cases). Unresolved: cases per coupling scheme in which the selected samples cannot
  separate the two hypotheses.}
  \label{tab:spindet}
  \begin{ruledtabular}
  \begin{tabular}{lccc}
    Selection & $g = \gD\beta$ & $g = \gD$ & Unresolved \\
    \hline
    del2 & 1.00 (0.97--1.02) & 1.00 (0.97--1.04) & 0 \\
    del1 & 0.98 (0.81--1.02) & 0.97 (0.80--1.03) & 0 \\
    std1 & 1.05 (0.81--262)  & 1.05 (0.74--263)  & 34 \\
  \end{tabular}
  \end{ruledtabular}
\end{table}

With the delayed window, the detector costs nothing.
Requiring both monopoles (del2) reproduces the parton-level $\Nfive$ to within 4\%,
because the selection then keeps almost the same events as the parton-level acceptance.
Requiring only one candidate (del1) does even better than the parton-level study: it
reaches $5\sigma$ with up to 20\% fewer recorded events and up to 34\% less luminosity.
The reason is that del1 also accepts events in which the second monopole is outside
$10^\circ < \theta < 170^\circ$, which the parton-level study discarded; these events add
both rate and information.
The luminosity needed with del1 stays below the baseline luminosity at every benchmark point
except PF alone at $\sqs = 3$~TeV and $M = 1.4$~TeV with $g = \gD\beta$, as at parton level.

With the standard window the picture changes at high mass.
At the highest benchmark mass of each energy (1.4, 3.2 and 4.0~TeV), the slow monopoles
arrive too late, and the selected samples resolve the spins in only 2 of the 36 cases; in
those two (DY, 10~TeV), $\Nfive$ is 180--260 times its parton-level value.
At the lower masses $\Nfive$ is close to its parton-level value (median 1.04).
The exception is PF at $\sqs = 3$~TeV and $M = 1$~TeV, where it grows by up to a factor 11.5.
The delayed readout is therefore needed to measure the spin of heavy monopoles, as well
as to find them.

\subsection{Machine-learning classifiers}
\label{sec:ml}

The optimal test uses the true kinematics, which an experiment does not see.
We now train classifiers on quantities measured by the tracker and compare them with the
optimal test on the same events.
The candidate is reconstructed from its in-time HIP hits.
The hit times are smeared by $\sigma_t$ and the positions by $10~\mu$m.
A fit $z = z_0 + a\,r + b\,r^2$ in the $r$--$z$ plane gives the polar angle at the vertex,
$\cot\theta = a$, and the curvature $b$.
For a monopole the field bends the track along $z$ rather than in the transverse plane, and
the sign of $b$ is the sign of the magnetic charge; it is correct for at least 99.97\% of
the candidates.
The fit also gives the longitudinal vertex position $z_0$.
The velocity follows from the time of flight of the hits, the collision time being known.
We also use the number of layers with HIP hits and the radius and $|z|$ of the outermost
hit, which distinguish monopoles that stop inside the tracker.
The candidates are ordered by the sign of $b$, and the event features are the number of
candidates, their azimuthal separation and the seven quantities above for each candidate,
16 in total.
We do not use the size of the energy deposit: it depends only weakly on the velocity of a
Dirac monopole, and a real readout would saturate.
The median velocity resolution is below 3\% in 35 of the 54 samples and below 16\% in all
but one benchmark, and $\cot\theta$ is measured to $4\times10^{-4}$--$3\times10^{-2}$.
The exception is PF at 3~TeV and $M = 1.4$~TeV, just below threshold: these monopoles are
so slow that they bend and slow down inside the tracker, and the resolution degrades to
36--39\% in velocity and 0.1 in $\cot\theta$.

For every benchmark, coupling scheme, selection and pair of spins we train two binary
classifiers: gradient-boosted decision trees (XGBoost~\cite{Chen:2016btl}) and a fully
connected neural network (DNN, PyTorch~\cite{Paszke:2019xhz}).
The events are split into 50\% for training, 10\% for validation and 40\% for testing.
They carry the weights of the coupling scheme, and each class is normalized to the same
total weight, so that the classifier output approximates $\ln r_{AB}$ up to a constant.
A logistic fit on the validation events calibrates the output into a score $s(x)$.
For $N$ events the test statistic is $T = \sum_i s(x_i)$, and $\Nfive$ is computed exactly as
for the optimal test, on the same test events.
By the Neyman--Pearson lemma the ratio $\Nfive^{\rm ML}/\Nfive^{\rm opt}$ is at least 1,
apart from statistical fluctuations, which we estimate for del1 from 20 bootstrap replicas
of the test events.
The DNN has three hidden layers of 128 nodes with SiLU activation and dropout 0.1.
It is trained with AdamW (learning rate $10^{-3}$, weight decay $10^{-4}$), the learning
rate is halved when the validation loss stalls, and training stops when it has not improved
for 30 epochs.
Inputs are clipped to the 0.1--99.9\% range of the training sample, and the features of a
missing second candidate are replaced by zero together with a flag.
The trees have depth 4, learning rate 0.03, a minimum child weight of 100 and an L2
penalty of 5, and early stopping on the validation set.
This regularization was chosen on one benchmark (DY, 3~TeV, $M = 1$~TeV): deeper, less
constrained trees overtrain, and shallower ones miss the rare events with large
$|\ln r|$.

\begin{table}[tbp]
  \caption{Ratio of $\Nfive$ obtained with a classifier on measured observables to $\Nfive$
  of the optimal test on the same events: median and central 68\% interval over the
  cases resolved by the optimal test (216 for del1 and del2, 148 for std1, of which the
  DNN and XGBoost fail to resolve 6 and 5). Last row: fraction of the del1
  cases in which a Kolmogorov--Smirnov test finds the training and test score distributions
  incompatible ($p < 0.01$), a sign of overtraining.}
  \label{tab:ml}
  \begin{ruledtabular}
  \begin{tabular}{lcc}
    Selection & DNN & XGBoost \\
    \hline
    del1 & 1.06 (1.02--1.19) & 1.10 (1.04--1.28) \\
    del2 & 1.05 (1.02--1.13) & 1.09 (1.03--1.20) \\
    std1 & 1.16 (1.04--1.34) & 1.20 (1.04--1.41) \\
    \hline
    KS $p < 0.01$ (del1) & 4\% & 57\% \\
  \end{tabular}
  \end{ruledtabular}
\end{table}

Table~\ref{tab:ml} summarizes the comparison.
Both classifiers come close to the bound.
With the delayed readout and one candidate (del1), the DNN needs a median of 6\% more
events than the optimal test, and XGBoost 10\% more.
The DNN does better in 77\% of the del1 cases, and its area under the ROC curve is 99.6\% of
the optimal one (median).
Most of the loss comes from learning a weak signal from a finite sample, not from the
measurement: XGBoost trained on the true velocities and angles reaches 1.07, only slightly
better than with the measured observables.
In four cases the DNN ratio is slightly below 1 (down to 0.96); all four are compatible
with 1 within the bootstrap interval.

Large ratios appear only where the spins are almost indistinguishable even for the
optimal test: for the DNN with del1, all ratios above 1.5 have an area under the ROC curve
of 0.52--0.54 for the optimal test, and with std1 or XGBoost of at most 0.61.
All six DNN ratios above 1.5 are for PF at 3~TeV and $M = 1.4$~TeV, the point at which
the velocity is also worst measured, and reach 4.5 for spin 0 against spin 1.
This point is dominated by DY anyway.
The luminosity needed by the DNN exceeds the baseline only there, as for the optimal test.

The DNN also generalizes better.
The median difference between its training and test ROC areas is 0.002, against 0.020
for XGBoost, and the Kolmogorov--Smirnov test flags overtraining in 4\% of the cases,
against 57\%.
Since every $\Nfive$ is evaluated on independent test events, overtraining cannot make a
classifier look better than it is; it only costs sensitivity.
We use the DNN for the results below; with XGBoost the spin-determination reach of
Sec.~\ref{sec:spinreach} changes by at most 1~GeV.

\subsection{Spin-determination reach}
\label{sec:spinreach}

We combine the parton-level reach of Sec.~\ref{sec:parton} with three correction factors,
measured for each channel at the nine benchmark masses:
\begin{equation}
  \Lfive^{\rm real} = \Lfive^{\rm opt}\, f_{\rm det}\, f_{\rm ML}\, f_{\rm syst}.
\end{equation}
Here $f_{\rm det}$ is the change of $\Lfive$ caused by the del1 selection
(Sec.~\ref{sec:spindetopt}), $f_{\rm ML}$ the ratio of the DNN to the optimal $\Nfive$, and
$f_{\rm syst}$ the inverse of the fraction of information that survives the shape
uncertainties (Sec.~\ref{sec:parton}).
Between the benchmark masses we interpolate $\ln f$ linearly in the mass, and beyond them
we keep the value at the nearest benchmark.
DY and PF events are combined as $1/\Lfive = 1/\Lfive^{\rm DY} + 1/\Lfive^{\rm PF}$.
At parton level this reproduces the $\Lfive$ of the combined optimal test to within a
factor 0.98--1.05 (median 1.000).

For DY the three factors have medians 0.98, 1.04 and 1.02, and none exceeds 1.45.
For PF the medians are 0.96, 1.11 and 1.04; the largest values, 4.5 for $f_{\rm ML}$ and
1.6 for $f_{\rm syst}$, both come from PF at 3~TeV and $M = 1.4$~TeV.
Together they raise the luminosity needed against the least favourable alternative spin by
a median of 5\%, and by at most 48\%, over all grid masses and true spins.
The bottom row of Fig.~\ref{fig:detreach} shows the result.
At the baseline luminosity, the spin is determined up to the highest grid mass in every
case but two.
The first is spin~0 with $g = \gD\beta$ at 7.6~TeV, whose reach stays at 3775~GeV,
5~GeV below the highest grid mass, both at parton level and after the detector.
The second is the same spin and coupling at 3~TeV, where the detector raises the
luminosity needed at 1490~GeV to 1.007 times the baseline.

For the unitarity-safe test, spin 0 against spin $\tfrac12$ in DY, the realistic
luminosity lies between 0.92 and 1.12 times the optimal one at every grid mass.
All results of this section use the selection of Sec.~\ref{sec:efficiency}; the effect of
the tight selection is discussed in Sec.~\ref{sec:bibreach}.
At the highest grid mass it is 76\%, 95\% and 31\% of the baseline luminosity at 3, 7.6
and 10~TeV for $g = \gD\beta$, and below 1\% of it for $g = \gD$.
A delayed readout, a classifier trained on tracker observables and the shape
uncertainties therefore leave the spin reach essentially where the optimal parton-level
analysis puts it.

\section{Beam-induced background}
\label{sec:bib}

The selection of Sec.~\ref{sec:efficiency} asks for deposits above 100~MIP on four tracker
layers.
Whether the BIB can fake such a candidate depends on how often it deposits that much energy
in a sensor, a number we have not found in published studies.
We have estimated it with our own simulation.

\subsection{Simulation of the background}
\label{sec:bibsim}

We do not have the BIB samples of the machine simulation, so we simulate the BIB particles
one at a time.
We take the components of Ref.~\cite{Collamati:2021sbv} (photons, neutrons, $e^\pm$, charged
hadrons and muons) and simulate them as eight species: photons, neutrons, electrons,
positrons, protons, $\pi^+$, $\pi^-$ and $\mu^-$.
Each particle starts 1~mm outside the beam pipe or the tungsten nozzles, through which the
BIB enters the detector, at $|z| < 2.3$~m, with a cosine-weighted direction about the
surface normal and a kinetic energy uniform in its logarithm over the range of the
component.
We use the Geant4 model of Sec.~\ref{sec:detector} with the FTFP\_BERT\_HP physics list,
which transports neutrons down to thermal energies, follow all secondaries for 1~$\mu$s,
and sum the energy deposited by all particles of an event in cells of
$1\times1$~mm$^2$ of the tracker sensors.
A cell is larger than a pixel, so it overestimates what a single pixel records.
We simulated $10^6$ neutrons, $5.5\times10^5$ of them between 0.1 and 1~GeV,
$5\times10^5$ photons, and $10^5$ particles of each other kind.

Each particle is weighted with the energy spectrum of its component, digitized from
Refs.~\cite{Collamati:2021sbv,Bartosik:2020xwr}, taking in each decade of energy the
largest of the published spectra.
The rates are normalized to the number of particles per bunch crossing entering the
detector region in Ref.~\cite{Collamati:2021sbv}, doubled for two beams; the charged
hadrons are counted three times, as protons, $\pi^+$ and $\pi^-$.
With this normalization the cells above 0.2~MIP in the innermost vertex layer have a
density of $4.0\times10^3$ per cm$^2$ and bunch crossing, against $3\times10^4$ hits per
cm$^2$ in the MAIA simulation at 10~TeV~\cite{MAIA:2025hzm}.
We therefore show the results both with this normalization and multiplied by a safety
factor of 10, which covers this difference with a margin of 1.3.
The published rates are for 1.5~TeV beams; the factor is also meant to cover the higher
beam energies and the differences between the transport codes, but we cannot quantify
these.

Electrons, positrons and photons never deposit more than 530~MIP in a cell.
The large deposits come from hadronic processes.
A slow $\pi^-$ captured by a silicon nucleus releases its rest energy in one place: among
$10^5$ simulated $\pi^-$, 360 cells exceed 1000~MIP and 4 exceed 3000~MIP.
Protons, $\pi^+$ and $\mu^-$ produce a few cells above 1000~MIP per $10^5$ particles, and
none above 3000~MIP.
Neutrons produce such cells only above 100~MeV: among $5.5\times10^5$ neutrons between 0.1
and 1~GeV, 21 cells exceed 1000~MIP and one exceeds 3000~MIP (3650~MIP), while slower
neutrons stay below 1000~MIP.
At most about 2\% of the neutrons have more than 100~MeV, but with $2\times10^8$ neutrons per
bunch crossing they still give the largest number of cells above 1000~MIP.

\subsection{Fake candidates}
\label{sec:bibfake}

In the transverse plane a monopole moves on a straight line from the beam axis, since
$B_z$ only bends it in the $r$--$z$ plane.
A fake candidate therefore needs HIP cells on $N$ distinct layers inside a road of width
1~mm around such a line.
We estimate the number of fakes per bunch crossing by summing, over all clusters of HIP cells
left by one BIB particle in one road, the probability that the other layers have a HIP cell
of another particle in the same road.
We use neither the $z$ coordinate nor the time of the hits.
The data set is taken as $5\times10^{12}$ bunch crossings, more than either stage of the
collider provides.

\begin{table}[tbp]
  \caption{Expected number of fake candidates from the BIB in the whole data set, for HIP
  threshold and number of layers, with the published BIB rates and with a safety factor of
  10.}
  \label{tab:bibfake}
  \begin{ruledtabular}
  \begin{tabular}{lccc}
    Threshold & Layers & Published rates & $\times 10$ \\
    \hline
    100~MIP  & $\ge 4$  & $3\times10^{18}$  & $3\times10^{19}$ \\
    1000~MIP & $\ge 10$ & $4\times10^{6}$   & $7\times10^{14}$ \\
    3000~MIP & $\ge 9$  & $4\times10^{-6}$  & $1\times10^{3}$ \\
    3000~MIP & $\ge 10$ & $6\times10^{-9}$  & 12 \\
  \end{tabular}
  \end{ruledtabular}
\end{table}

Table~\ref{tab:bibfake} shows the result.
The selection of Sec.~\ref{sec:efficiency} would be swamped: in the vertex detector a
deposit above 100~MIP is present in almost every road of almost every layer.
This conclusion rests on thousands of simulated deposits.
The rate falls steeply with the threshold and with the number of layers.
In our estimate, deposits of at least 3000~MIP on at least ten layers leave the data set
practically free of fakes: 12 fake candidates with the safety factor, and $6\times10^{-9}$
without.
We call this the tight selection.

This second estimate is much less certain than the first, for two reasons.
First, it rests on five simulated cells above 3000~MIP, four from $\pi^-$ and one from a
neutron.
For the other species, and for neutrons below 100~MeV, the simulation found none; with
$2\times10^8$ neutrons per bunch crossing, our statistics cannot exclude a rate of such
deposits large enough to swamp this selection as well.
Second, the number of fakes grows roughly as the tenth power of this rate, so an error of
a few in the normalization changes it by orders of magnitude.
The tight selection is therefore an example of what a tighter selection can achieve.
It has to be confirmed with the full background simulation of the machine, which can also
use the $z$ coordinate and the time of the hits.

A monopole crosses about 12 tracker layers and deposits more than 3000~MIP in each, unless
it is slow: Ahlen's energy loss falls below 3000~MIP for $\beta \lesssim 0.2$.
With the delayed readout, the tight selection lowers $\varepsilon_1$ by a median of
0.7\% over the 54 samples, and by at most 5.3\% except at the highest benchmark mass of
each energy, where the loss reaches 45\% (PF at 3~TeV and $M = 1.4$~TeV).
At the grid masses 10--50~GeV below threshold, where $\beta$ is below 0.15, at most 2.6\% of
the events are selected, and none at 7.6 and 10~TeV.

\subsection{Reach with the tight selection}
\label{sec:bibreach}

We repeat the discovery reach of Sec.~\ref{sec:discovery} with the efficiencies of the
tight selection, taking its fake estimate at face value, and an expected background
$b = 12$, for which a $5\sigma$ observation needs $s = 21$ events.
With the delayed readout the reach is 1476--1490, at least 3700 and at least 4800~GeV at
$\sqs = 3$, 7.6 and 10~TeV, for all spins and both couplings, instead of 1490, 3780 and
4950~GeV.
This is 96--99\% of the kinematic limit; the next grid masses, 3780 and 4950~GeV, are not
reached because no monopole is selected there.
With the standard window the reach falls from 1.2, 2.8 and 4.0~TeV to 0.8, 1.6 and 2.5~TeV,
about half of the kinematic limit.
For the spin we scale the luminosity of each channel by the loss of efficiency, assuming
that the selected events carry the same information per event; this neglects that the
tighter selection removes mainly the slowest monopoles.
The spin is then determined up to at least 1468, 3700 and 4800~GeV at the baseline
luminosity.
If the tight selection is confirmed to remove the BIB, the BIB costs only the last few percent of the
mass range with the delayed readout.

\section{Conclusions}
\label{sec:conclusions}

We have studied the production, detection and spin determination of Dirac monopoles of
spin 0, $\tfrac12$ and 1 at a muon collider with $\sqs = 3$, 7.6 and 10~TeV, through
Drell--Yan and photon fusion and with both coupling schemes.
The events were generated with validated effective models, propagated through a Geant4
model of the MAIA detector with Ahlen's energy loss, and analysed with the exact
likelihood ratio and with machine-learning classifiers.
Our main findings are the following.

\begin{enumerate}
\item \emph{A delayed tracker readout is essential.}
  Near threshold the monopoles are slow, and their hits fall outside the standard MAIA time
  window.
  With that window the selection efficiency vanishes 10--20\% below the kinematic limit,
  at a mass that depends on the assumed time resolution.
  A readout window of 25~ns recovers the events: at least one candidate is found in
  93--100\% of the events in every benchmark sample, and the remaining loss is geometric.
  With the delayed readout the efficiency changes by at most 0.22\% when the HIP
  threshold is varied between 30 and 300~MIP, or the hit efficiency, the time resolution,
  the layer requirement or the energy-loss model are varied.

\item \emph{Discovery close to the kinematic limit.}
  With the delayed readout, a $5\sigma$ observation reaches 1.49, 3.78 and 4.95~TeV at
  $\sqs = 3$, 7.6 and 10~TeV, 10--50~GeV below $\sqs/2$, for every spin and both couplings.
  Even for spin 0 with $g = \gD\beta$, which has the smallest cross section, this needs at
  most 4\% of the baseline luminosity.
  The beam-induced background swamps the loose selection behind this result.
  In our estimate a tighter selection removes it and still reaches 1.47, 3.70 and 4.80~TeV,
  96--99\% of the kinematic limit, but this estimate has to be confirmed (see below).

\item \emph{The spin of a DY monopole can be measured.}
  For DY, spin 0 and spin $\tfrac12$ respect partial-wave unitarity at all velocities, so
  their tree-level shapes are trustworthy.
  The optimal test separates them at $5\sigma$ with 40--100 events at our benchmark masses,
  and, with the selection of Sec.~\ref{sec:efficiency}, up to the highest grid mass within
  the baseline luminosity.
  The detector selection, a neural network trained on tracker observables and the shape
  uncertainties change the luminosity needed by at most 12\%.

\item \emph{Machine learning comes close to the optimal bound.}
  Trained on 16 tracker observables, a neural network needs a median of 6\% more events
  than the exact likelihood ratio on the same events, and gradient-boosted trees 10\% more.
  Large losses occur only where the spins are almost indistinguishable even for the
  optimal test.
  Comparing every classifier with the Neyman--Pearson bound shows how much information an
  analysis leaves unused, which a comparison between classifiers alone cannot do.
\end{enumerate}

Spin 1 in DY at high velocity ($\beta \gtrsim 0.8$) and all spins in PF violate tree-level
unitarity, except very close to threshold for $g = \gD\beta$.
For these benchmark models the spin is also determined up to the highest grid mass, or
within 5~GeV of it, at all three energies, but these results show what the angular information can do, not what a
monopole would actually produce.
The same caveat applies to every collider search that uses these effective models.

Two limitations remain.
Our estimate of the beam-induced background uses single BIB particles normalized to
published rates, not the full background overlay.
That the loose selection is swamped is robust, but the result at 3000~MIP rests on five
simulated deposits, and our statistics cannot exclude a larger rate of such deposits; it
must be checked with the full simulation of the machine background.
And the non-perturbative coupling means that the absolute cross sections, unlike the
shapes we use for the spin, are uncertain by large factors.
This hardly affects the discovery reach with the selection of Sec.~\ref{sec:efficiency}: at
the highest grid mass it holds even if the cross section is 25 times smaller than
predicted.

A muon collider could therefore find a Dirac monopole up to almost half its center-of-mass
energy and, for a Drell--Yan monopole, tell whether it is a scalar or a fermion.
This requires the tracker to record hits that arrive nanoseconds late, which should be
part of the detector design, and a selection that removes the beam-induced background,
which the full background simulation has to confirm.

\appendix
\section{Sign of the magnetic-moment terms}
\label{app:moment}

We use the metric $(+,-,-,-)$ and $\sigma^{\mu\nu} = \tfrac{i}{2}[\gamma^\mu,\gamma^\nu]$.
With $D_\mu = \partial_\mu + i g A_\mu$, the spin-$\tfrac12$ Pauli term of
Eq.~\eqref{eq:L12} is
\begin{equation}
  \mathcal L_{\rm Pauli} = -\frac{g\,\kt}{2M}\,\bar\psi\,\sigma^{\mu\nu}\psi\,F_{\mu\nu} .
  \label{eq:pauli}
\end{equation}
For an incoming photon of momentum $q$, the minimal coupling and Eq.~\eqref{eq:pauli}
together give the vertex $-ig\,\Gamma^\mu$ with
\begin{equation}
  \Gamma^\mu = \gamma^\mu F_1 + \frac{i\sigma^{\mu\nu}q_\nu}{2M}\,F_2,
  \qquad F_1 = 1,\quad F_2 = 2\kt .
\end{equation}
The Gordon decomposition,
$\bar u(p')\gamma^\mu u(p) = \bar u(p')\big[(p+p')^\mu + i\sigma^{\mu\nu}q_\nu\big]u(p)/(2M)$,
shows that the spin-dependent part of the coupling is proportional to $F_1 + F_2$.
The gyromagnetic ratio is therefore $g_R = 2(F_1 + F_2) = 2(1 + 2\kt)$, the
definition of Ref.~\cite{Baines:2018ltl}.

The relative sign of $F_1$ and $F_2$ can be checked without reference to phase
conventions.
In terms of the timelike form factors $G_M = F_1 + F_2$ and
$G_E = F_1 + \hat s F_2/(4M^2)$, the DY cross section is
\begin{equation}
  \sigma_{1/2} = \frac{4\pi\alpha\alpha_g\,\beta}{3\hat s}
  \left[\,|G_M|^2 + \frac{2M^2}{\hat s}\,|G_E|^2\right].
\end{equation}
With $F_2 = 2\kt$ this reproduces Eq.~(32) of Ref.~\cite{Baines:2018ltl} (for a muon
beam) term by term, including the term linear in $\kt$.
It also agrees with our MadGraph model at $\kt = 0$, $\pm1$, and $0.5$.
The opposite sign would reverse the linear term.
The UFO model of Ref.~\cite{Baines:2018ltl} takes the dipole coupling in GeV$^{-1}$ with the
opposite sign; we therefore set it to $-\kt/M$ (Sec.~\ref{sec:generation}).
The magnetic-moment parameter $\hat\kappa_f$ of Ref.~\cite{Yang:2022ilt} equals $-\kt$.

For spin 1, the term $+ig\kappa\,W^\dagger_\mu W_\nu F^{\mu\nu}$ of Eq.~\eqref{eq:L1} has the
form of the standard $WW\gamma$ coupling with $g_1 = 1$ and $\lambda = 0$, for which
$g_R = 1 + \kappa$~\cite{Hagiwara:1986vm}.
We check the sign physically.
At $\kappa = 1$, our PF cross section equals the textbook result for
$\gamma\gamma \to W^+W^-$ in a Yang--Mills theory, which has $g_R = 2$, at all energies.
Our DY cross sections for $\kappa = 0$, 1 and 2 also agree with Ref.~\cite{Yang:2022ilt}.

\bibliography{refs,refs_extra}

\end{document}